\documentclass[a4paper,11pt]{article}
\usepackage{pos}
\usepackage{amsmath}
\usepackage{graphicx}

\title{Studies of $b \to d\ell^+\ell^-$ decays at LHCb}
\ShortTitle{Studies of $b \to d\ell^+\ell^-$ decays at LHCb}
\author*[a]{Felipe Luan Souza de Almeida}
\onbehalf*{on behalf of the LHCb collaboration}
\affiliation[a]{ICCUB, Universitat de Barcelona, Barcelona, Spain}
\emailAdd{felipe.luan@cern.ch}

\abstract{Rare $b\to d\ell^+\ell^-$ decays offer sensitive tests of the Standard Model (SM) in a comparatively unexplored sector of flavour physics. Their study can provide complementary information on the flavour structure of possible new interactions
and may help clarify the origin of the tensions observed in $b\to s\mu^+\mu^-$ measurements.
This contribution presents recent LHCb results based on
$pp$ collision data collected during Run~1 and Run~2 at centre-of-mass energies of 7, 8, and $13\,\mathrm{TeV}$, corresponding to $9\,\mathrm{fb}^{-1}$. For $B^\pm\to\pi^\pm\mu^+\mu^-$, these include the first measurements of the $CP$ asymmetry and of the branching-fraction ratio to $B^\pm\to K^\pm\mu^+\mu^-$ in intervals of the dilepton invariant-mass squared, the most precise measurement of the differential branching fraction, and the first angular analysis of this decay. The contribution also presents the first
evidence for a $b\to de^+e^-$ transition, obtained with a significance of $3.2\sigma$ in the search for
$B^+\to\pi^+e^+e^-$.}

\FullConference{43rd International Conference on High Energy Physics (ICHEP 2026)\\
30 July to 5 August, 2026\\
Natal, Brazil\\}

\newcommand{\Btopimumu}{\ensuremath{B^+ \to \pi^+\mu^+\mu^-}}
\newcommand{\Btopiee}{\ensuremath{B^+ \to \pi^+e^+e^-}}
\newcommand{\Btopill}{\ensuremath{B^+ \to \pi^+\ell^+\ell^-}}
\newcommand{\btodll}{\ensuremath{b \to d\ell^+\ell^-}}
\newcommand{\btosll}{\ensuremath{b \to s\ell^+\ell^-}}
\newcommand{\btosmm}{\ensuremath{b \to s\mu^+\mu^-}}
\newcommand{\qsqunit}{\ensuremath{\mathrm{GeV}^2/c^4}}

\begin{document}
\maketitle

\section{Introduction}

Flavour-changing neutral-current (FCNC) decays are forbidden at tree level in the Standard Model (SM) and occur only via penguin and box amplitudes. This suppression renders the decay rates and angular
distributions, as well as charge-parity ($CP$) asymmetries, sensitive to new particles and interactions~\cite{Archilli:2017review}. Multiple measurements in \btosmm{} decays show tensions with SM predictions~\cite{ref4,ref7}.

In the weak effective theory, local operators form a low-energy interaction basis, while their Wilson coefficients, $\mathcal{C}_i$, encode short-distance physics at $\mu\sim m_b$. For $b\to (s,d)\ell^+\ell^-$ transitions, the relevant operators include the electromagnetic dipole operator $\mathcal{O}_7$ and the vector and axial-vector semileptonic operators $\mathcal{O}_9$ and $\mathcal{O}_{10}$. Heavy new physics (NP) could shift these coefficients from their SM values or generate additional operators. Hadronic matrix elements,
including nonlocal contributions from four-quark operators, complicate this interpretation by potentially mimicking such shifts~\cite{ref14}. Their differing dependence on the dilepton invariant-mass squared, $q^2\equiv m^2(\ell^+\ell^-)$, motivates measurements across $q^2$ to help distinguish these effects~\cite{Archilli:2017review,Hambrock:2015Bpi}.

The less-studied \btodll{} transitions offer a complementary probe
of the flavour structure of NP: their short-distance SM rates are
suppressed relative to \btosll{} by about $|V_{td}/V_{ts}|^2$, a suppression NP need not share. In \btodll{}, all three
Cabibbo--Kobayashi--Maskawa (CKM) products $V_{pb}V_{pd}^*$
($p=u,c,t$) are $\mathcal{O}(\lambda^3)$ in the Wolfenstein
expansion, whereas in \btosll{} the up-quark product is suppressed
by $\lambda^2$ relative to the others. Nonlocal up-quark contributions can thus compete with charm, allowing sizeable direct $CP$ asymmetries through interference between amplitudes with different weak and strong phases. A nonlocal origin of the \btosll{} tensions therefore
need not produce the same apparent $\mathcal{C}_9$ shift in
\btodll{}; for $B^\pm\to K^\pm\ell^+\ell^-$ and
$B^\pm\to\pi^\pm\ell^+\ell^-$, similar shifts can arise if charm
dominates and $U$-spin breaking is small. Together, rates and direct $CP$
asymmetries can help separate nonlocal effects from
NP~\cite{Hambrock:2015Bpi,Kamenik:2024CPodd}.

This article reviews three LHCb measurements of \Btopill{} decays~\cite{LHCb:2026_pimumu_dbr_cpa,LHCb:2026xvw,LHCb:2026dfm}. All analyses use $pp$ collision data collected during Run~1 and Run~2 at centre-of-mass energies of 7, 8, and $13\,\mathrm{TeV}$, corresponding to $9\,\mathrm{fb}^{-1}$. Charge-conjugate decays are implied unless otherwise stated.

\section{\texorpdfstring{\Btopimumu}{B+ to pi+ mu+ mu-} decays}
\label{sec:mumu}

The pattern of $CP$ violation in $B^\pm\to\pi^\pm\mu^+\mu^-$ is of significant theoretical interest. SM calculations predict sizeable $q^2$-dependent $CP$ asymmetries~\cite{Hambrock:2015Bpi}. At the same time, $CPT$ invariance requires $CP$-odd rate differences to cancel when summed over final states connected by rescattering. Since there is no clear partner channel for $\pi^\pm\mu^+\mu^-$, Ref.~\cite{bediaga2026} argues that the integrated asymmetry should vanish if the final state is effectively isolated from inelastic rescattering. Measurements of both the $q^2$ dependence and the integrated asymmetry can thus probe how this $CPT$ constraint is realised in this decay. Comparisons with $B^\pm\to K^\pm\mu^+\mu^-$ provide an additional opportunity: $U$-spin relations between $CP$-odd rate differences allow nonlocal hadronic contributions to cancel in the symmetry limit, helping distinguish them from possible NP effects~\cite{Kamenik:2024CPodd}.

Previous LHCb analyses observed this decay~\cite{ref15} and measured its differential branching fraction, integrated $CP$ asymmetry and $|V_{td}/V_{ts}|$~\cite{ref16}; the full Run~1 and Run~2 dataset now permits a more detailed study, including the angular distribution.

\subsection{Differential branching fractions and \texorpdfstring{$CP$}{CP} asymmetries}

The updated rate analysis determines the differential branching fraction, direct $CP$ asymmetry and ratio to
$B^\pm\to K^\pm\mu^+\mu^-$ in intervals of
$q^2$~\cite{LHCb:2026_pimumu_dbr_cpa}. For $h=\pi,K$, let $D_i^{h^\pm}$ denote the differential branching fraction of $B^\pm\to h^\pm\mu^+\mu^-$ averaged over the $i$th $q^2$ bin.
The asymmetry and ratio are 
\begin{equation}
 \mathcal{A}^{CP}_i=
 \frac{D_i^{\pi^-}-D_i^{\pi^+}}{D_i^{\pi^-}+D_i^{\pi^+}},
 \qquad
 R_{\pi/K,i}=
 \frac{D_i^{\pi^-}+D_i^{\pi^+}}{D_i^{K^-}+D_i^{K^+}}.
 \label{eq:acp_ratio}
\end{equation}

These observables are extracted from a simultaneous unbinned maximum-likelihood fit, with branching fractions normalised to $B^\pm\to J/\psi K^\pm$ and corrections for production and detection asymmetries applied to obtain the physical $CP$ asymmetry.

\begin{figure}[tbp]
 \centering
 \includegraphics[width=.32\textwidth]{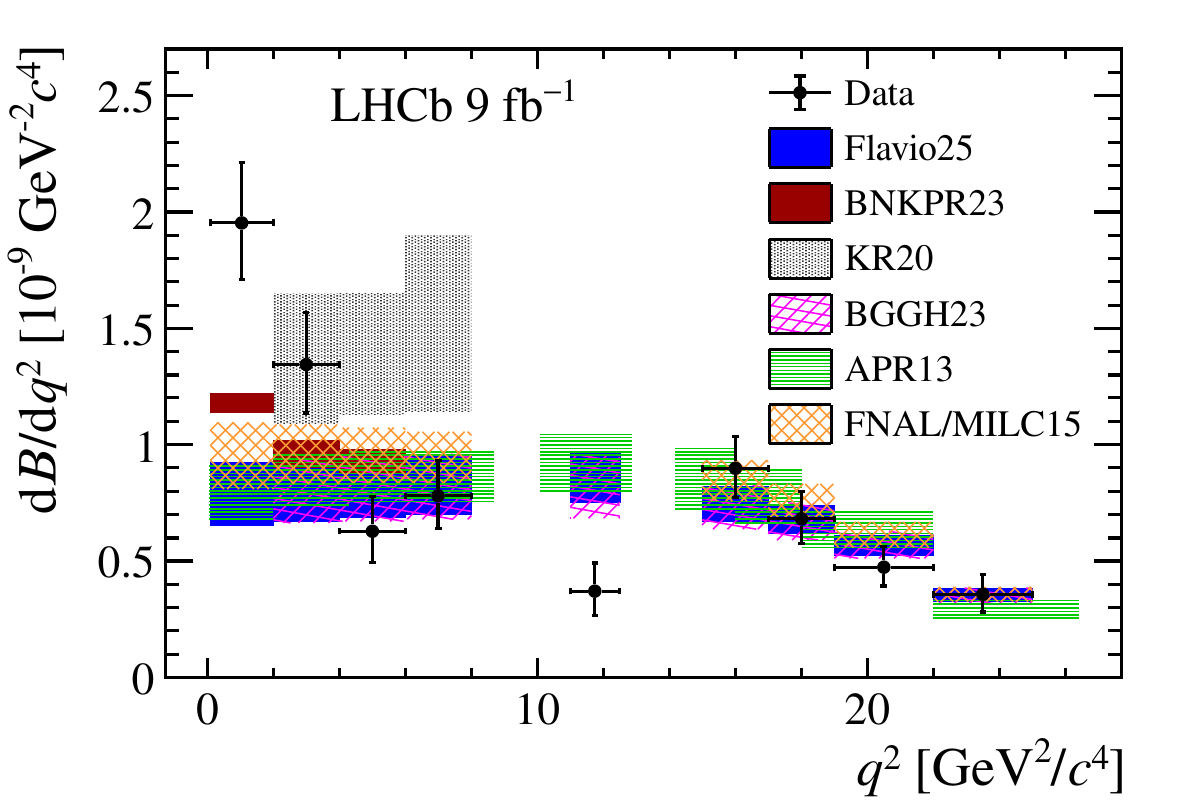}\hfill
 \includegraphics[width=.32\textwidth]{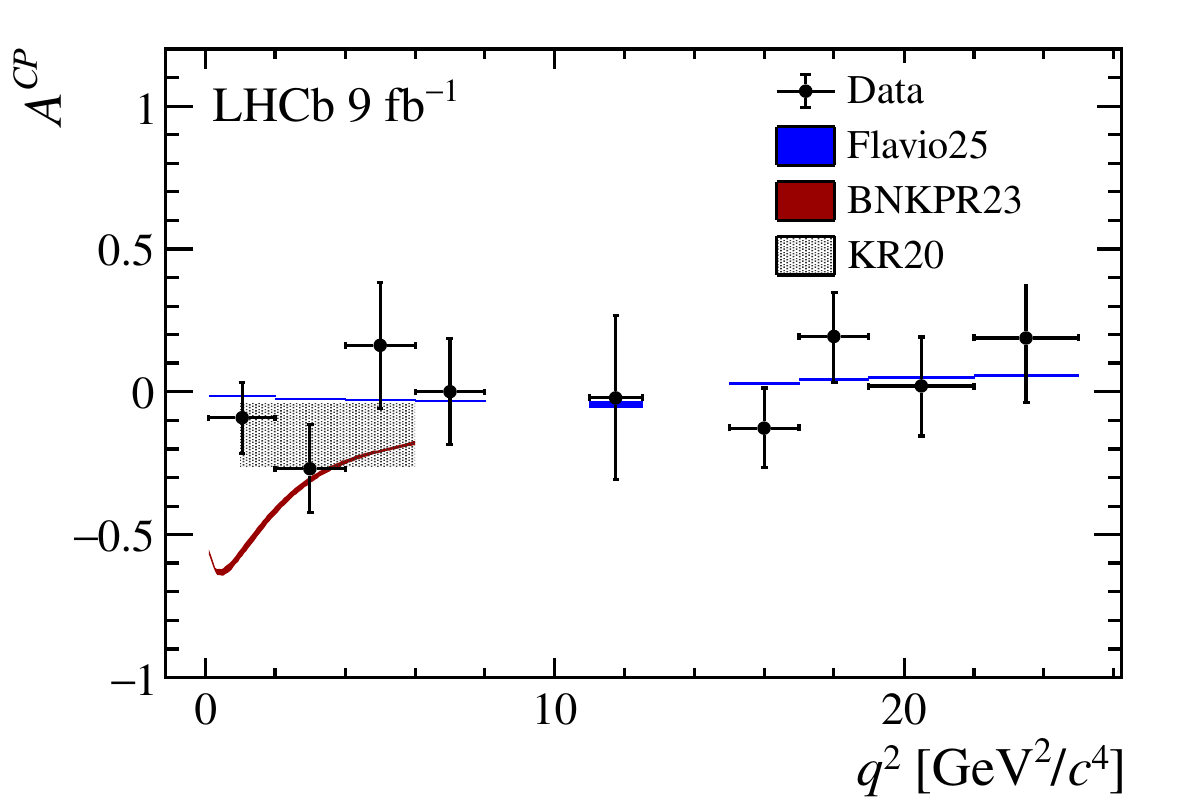}\hfill
 \includegraphics[width=.32\textwidth]{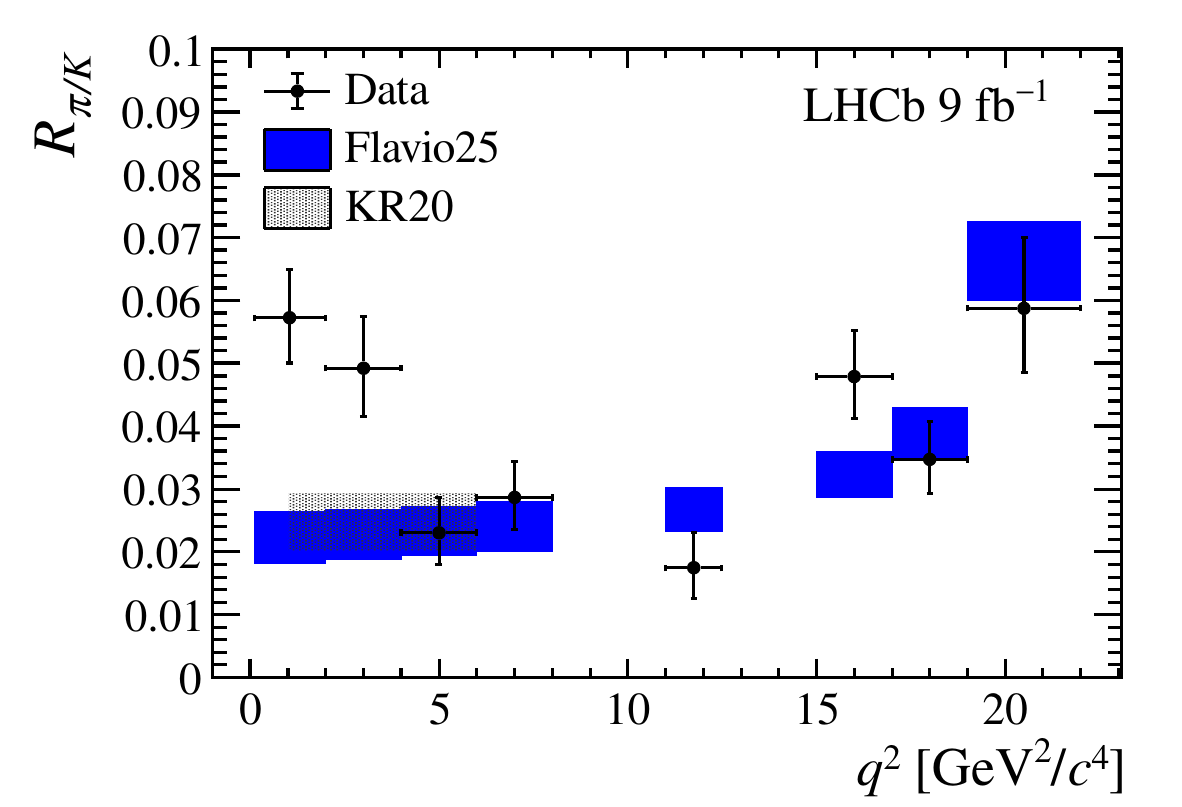}
 \caption{Differential branching fraction (left), direct $CP$ asymmetry (centre) and $R_{\pi/K}$ (right) versus $q^2$, with SM predictions. Uncertainties combine statistical and systematic contributions in quadrature. Reproduced from Ref.~\cite{LHCb:2026_pimumu_dbr_cpa}, where prediction labels and sources are given.}
 \label{fig:bf_acp}
\end{figure}

As shown in Fig.~\ref{fig:bf_acp}, the measured differential branching fraction lies above the SM predictions in the two lowest $q^2$ bins, most significantly in the first, and below them in the bin between the $J/\psi$ and $\psi(2S)$ resonances. Depending on the calculation and the $q^2$ intervals compared, the differences are equivalent to $1.4$--$3.8\sigma$. The largest difference is with respect to the \textsc{flavio} prediction~\cite{Straub:2018kue} (Flavio25 in Fig.~\ref{fig:bf_acp}), which omits light-quark and charmonium resonance effects, illustrating the importance of the hadronic treatment. No significant $CP$ asymmetry is seen in any individual bin.

Fitting $R_{\pi/K}$ and $\mathcal{A}^{CP}$ in $2<q^2<6\,\qsqunit$ jointly, with the Wolfenstein parameters $\rho$ and $\eta$ as nuisance parameters and theoretical input for nonlocal contributions, the
analysis obtains $|V_{td}/V_{ts}|=0.241^{+0.030}_{-0.027}$,
$1.3\sigma$ above the then world average~\cite{LHCb:2026_pimumu_dbr_cpa}.
A \textsc{flavio} fit to the binned branching fractions in $0.1<q^2<8\,\qsqunit$, neglecting light-quark resonances, finds $\mathcal{C}_9^{bd\mu\mu}$ compatible with the SM at $0.6\sigma$ and, assuming minimal flavour violation, within $1.7\sigma$ of the $\mathcal{C}_9^{bs\mu\mu}$ shift favoured by $B^0\to K^{*0}\mu^+\mu^-$~\cite{ref7}, a pattern also compatible with a common nonlocal origin.

\subsection{Angular analysis}

The first angular analysis of \Btopimumu{} offers a complementary test by examining the forward-backward asymmetry $A_{\mathrm{FB}}$ and the flat term $F_H$~\cite{LHCb:2026xvw}. When higher-order QED effects are neglected, the normalised distribution within a $q^2$ interval is
\begin{equation}
 \frac{1}{\Gamma}\frac{\mathrm{d}\Gamma}{\mathrm{d}\cos\theta_l}
 =\frac{3}{4}(1-F_H)(1-\cos^2\theta_l)
 +\frac{F_H}{2}+A_{\mathrm{FB}}\cos\theta_l.
 \label{eq:angular}
\end{equation}
Here, $\theta_l$ denotes the angle between the $\mu^+$ direction and the direction opposite to the pion in the dimuon rest frame for a $B^+$ decay. Both observables are sensitive to scalar, pseudo-scalar and tensor interactions; the SM predicts $A_{\mathrm{FB}}\simeq0$ and a small value of $F_H$ away from the kinematic endpoints.

\begin{figure}[h]
 \centering
 \includegraphics[width=.40\textwidth]{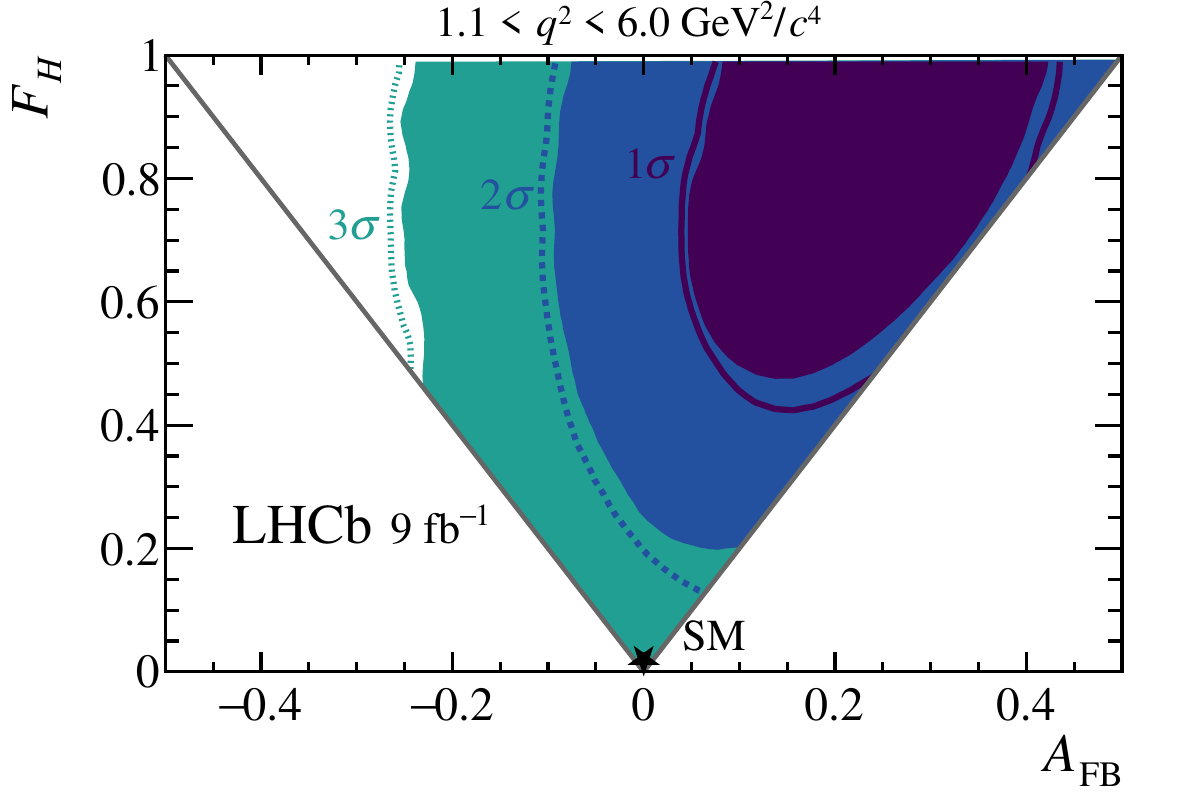}
 \includegraphics[width=.40\textwidth]{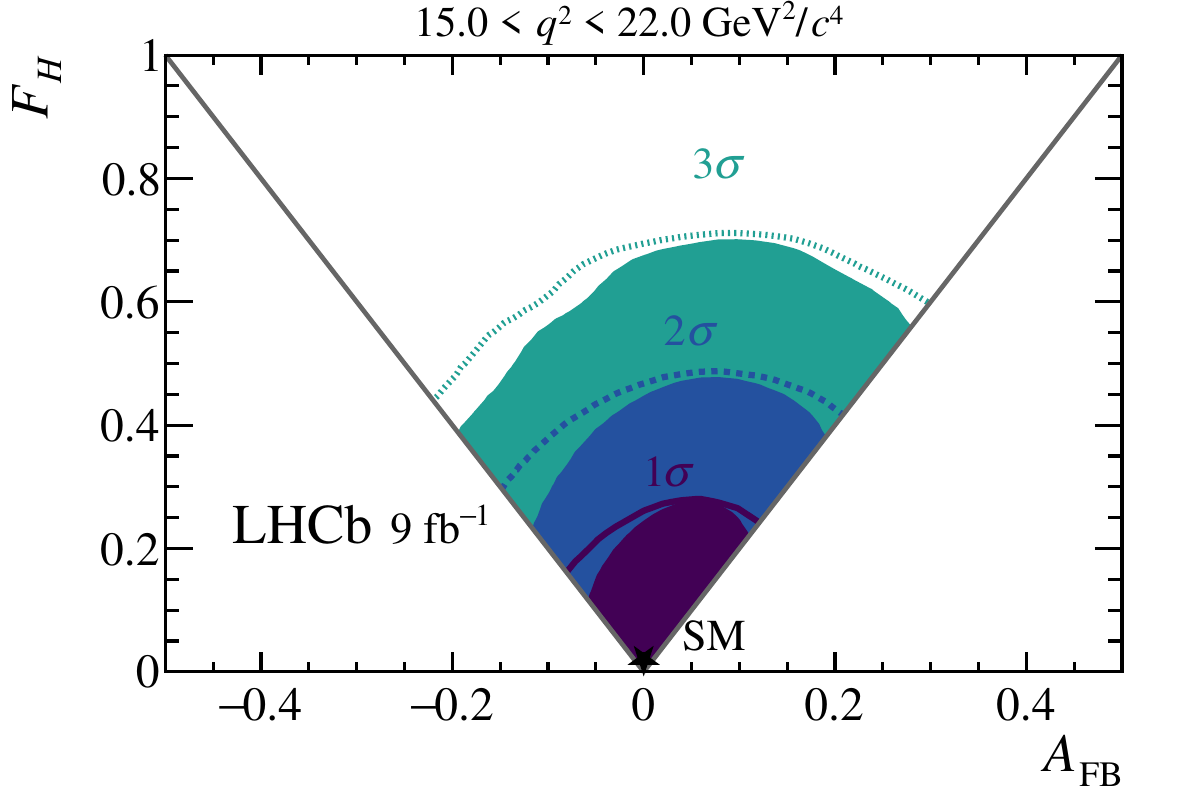}
 \caption{Confidence regions for $A_{\mathrm{FB}}$ and $F_H$ at low (left) and high (right) $q^2$. Shading shows statistical intervals; contours include systematics, and grey lines bound the physical region. Reproduced from Ref.~\cite{LHCb:2026xvw}.}
 \label{fig:ang}
\end{figure}

A simultaneous fit to the $\pi^+\mu^+\mu^-$ mass and $\cos\theta_l$ distributions determines the observables in $1.1<q^2<6.0\,\qsqunit$ and $15.0<q^2<22.0\,\qsqunit$. The Feldman--Cousins regions in Fig.~\ref{fig:ang} show the SM point within the $1\sigma$ region at high $q^2$, and a mild tension at low $q^2$, where it lies outside the $2\sigma$ but within the $3\sigma$ region, driven by a large $F_H$ and positive $A_{\mathrm{FB}}$~\cite{LHCb:2026xvw}. The low-$q^2$ interval starts above the $\rho$, $\omega$ and $\phi$ resonances~\cite{Hambrock:2015Bpi}, whose tails enter as vector contributions and are therefore not expected to account for this tension.

\section{\texorpdfstring{\Btopiee}{B+ to pi+ e+ e-} decays}
\label{sec:ee}

Although the SM predicts a branching fraction for \Btopiee{} comparable to that of \Btopimumu{}, up to lepton-mass and QED effects, this decay has not yet been observed. The most stringent previous limit, from the Belle and Belle~II collaborations, is $\mathcal{B}(B^+\to\pi^+e^+e^-)<5.4\times10^{-8}$ at 90\% confidence level~\cite{Belle:2024bdll}.

Electrons are more challenging at LHCb: bremsstrahlung degrades the invariant-mass resolution, while lower trigger efficiencies and tighter rejection of misidentified hadrons reduce the signal efficiency relative to muons. The analysis therefore recovers radiated energy where possible and separates candidates with and without recovered photons.

\begin{figure}[ht]
 \centering
 \includegraphics[width=.96\textwidth]{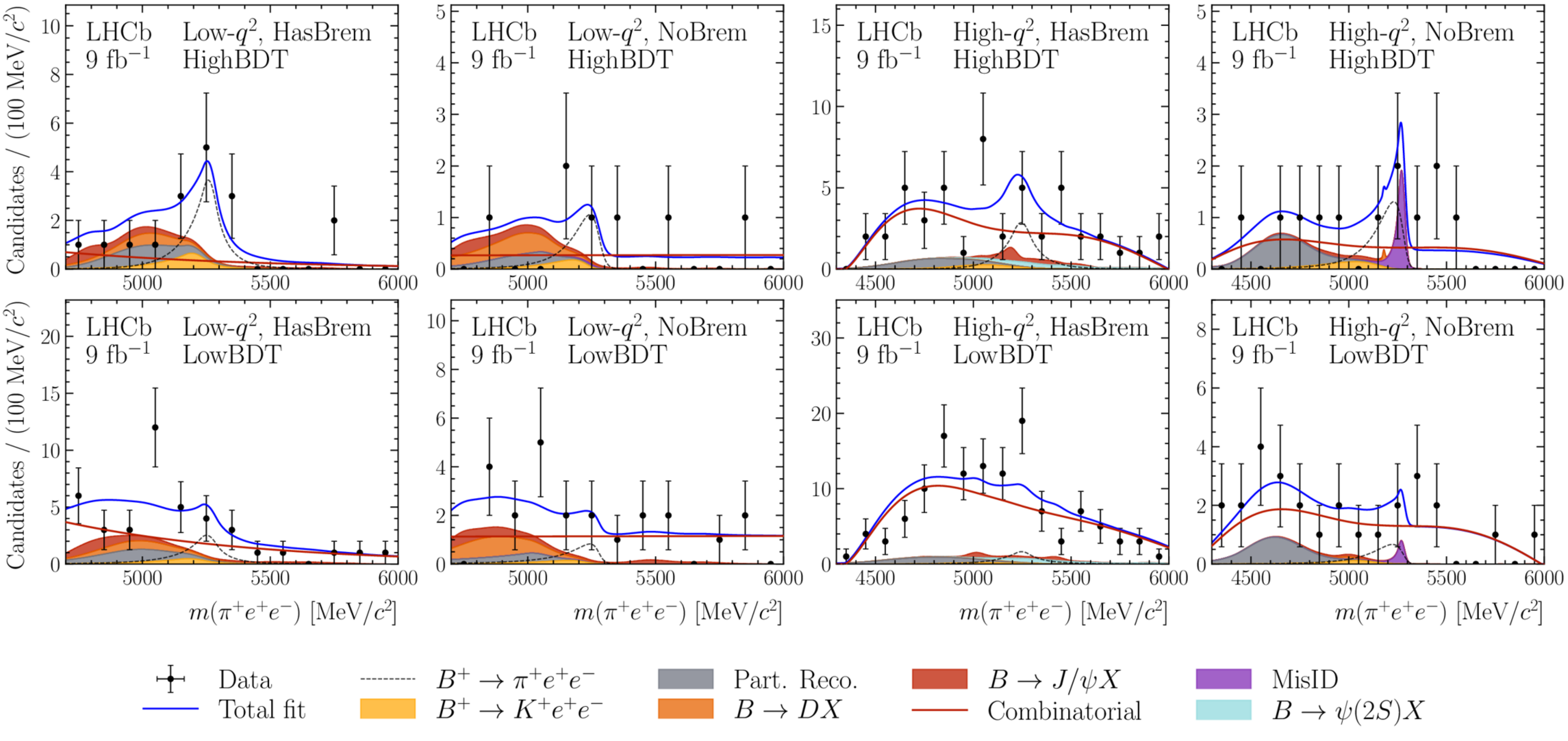}
 \caption{Invariant-mass distributions of selected
 $B^+\to\pi^+e^+e^-$ candidates in the eight signal categories, with the fitted signal and background contributions. Reproduced from Ref.~\cite{LHCb:2026dfm}.}
 \label{fig:piee}
\end{figure}

The LHCb search~\cite{LHCb:2026dfm} uses $q^2\in[0.045,6]\,\qsqunit$ and $q^2\in[15,25]\,\qsqunit$, below and above the narrow charmonium resonances.
A simultaneous invariant-mass fit combines eight categories defined by $q^2$, bremsstrahlung recovery and
boosted-decision-tree output (Fig.~\ref{fig:piee}).
The branching fraction is a parameter common to all categories and, with normalisation to \mbox{$B^+\to K^+J/\psi(\to e^+e^-)$}, determines the signal yield in category $i$ as
\begin{equation}
 N_i^{\mathrm{sig}}
 =\mathcal{B}(B^+\to\pi^+e^+e^-)\,
  \frac{N^{\mathrm{norm}}}
  {\mathcal{B}(B^+\to K^+J/\psi)\,\mathcal{B}(J/\psi\to e^+e^-)}\,
  \frac{\epsilon_i^{\mathrm{sig}}}{\epsilon^{\mathrm{norm}}},
 \label{eq:ee_normalisation}
\end{equation}
where $N^{\mathrm{norm}}$ is the fitted normalisation yield, and $\epsilon_i^{\mathrm{sig}}$ and $\epsilon^{\mathrm{norm}}$ are the corresponding efficiencies, with $\epsilon_i^{\mathrm{sig}}$ including the fraction of the modelled total signal in category $i$.

The fit yields a signal with a significance of $3.2\sigma$, accounting for systematic uncertainties, and constitutes the first evidence for a $b\to de^+e^-$ transition. Extrapolating to the full $q^2$ range with a simulated signal model that excludes charmonium resonances gives
\begin{equation}
 \mathcal{B}(B^+\to\pi^+e^+e^-)
 =\left(2.4^{+0.9\,+0.4}_{-0.8\,-0.2}\right)\times10^{-8},
 \label{eq:ee_total}
\end{equation}
where the first uncertainties are statistical and the second are systematic.

Allowing the branching fractions to vary independently in the
two $q^2$ regions gives
\begin{align}
 \mathcal{B}(B^+\to\pi^+e^+e^-)^{[0.045,6]\,\qsqunit}
 &=\left(0.76^{+0.30\,+0.14}_{-0.27\,-0.08}\right)\times10^{-8},
 \label{eq:ee_low}\\
 \mathcal{B}(B^+\to\pi^+e^+e^-)^{[15,25]\,\qsqunit}
 &=\left(0.40^{+0.52\,+0.24}_{-0.45\,-0.22}\right)\times10^{-8}.
 \label{eq:ee_high}
\end{align}
The signal significance is $3.2\sigma$ at low $q^2$, equal to that of the combined fit, and $0.8\sigma$ at high $q^2$, so the evidence comes from the low-$q^2$ region. All results are consistent with the SM expectation based on lattice-QCD form factors~\cite{FermilabLattice:2015cdh}, which for the total branching fraction is $(2.04\pm0.21)\times10^{-8}$; for comparison, $\mathcal{B}(B^+\to\pi^+\mu^+\mu^-)=(1.83\pm0.25)\times10^{-8}$~\cite{ref16}.

\section{Conclusions and outlook}

The three LHCb measurements reviewed here extend the experimental study of \btodll{} decays to differential $CP$ asymmetries and angular observables, alongside improved branching-fraction measurements. The first evidence for \Btopiee{} also opens the prospect of testing lepton flavour universality in this sector.

The apparent tensions at low $q^2$ in \Btopimumu{} make this region particularly interesting for future measurements. LHCb Run~3 data will improve precision and potentially allow finer $q^2$ binning, helping establish whether these features persist and how they evolve across the spectrum. Interpreting the rates will require better control of nonlocal hadronic contributions, while improved sensitivity to \Btopiee{} could yield the first
observation of a $b\to de^+e^-$ transition. Comparisons with \btosll{} measurements will further test the flavour structure of NP and possible explanations
for the flavour anomalies.

\end{document}